\documentclass[final]{clv2025}

\usepackage{amsmath}
\usepackage{booktabs}

\usepackage{appendix}

\usepackage{array}
\usepackage{booktabs}
\usepackage{tabularx}
 
\newlength{\blockgap}
\newcolumntype{L}[1]{>{\raggedright\arraybackslash\setlength{\parskip}{\blockgap}%
 \hsize=#1\hsize}X}
 
\newsavebox{\spanbox}
\newcommand{\spanningcell}[1]{\sbox{\spanbox}{\parbox[t]{\hsize}{%
 \raggedright\setlength{\parskip}{\blockgap}#1}}\smash{\usebox{\spanbox}}}

\usepackage{tikz}
\usetikzlibrary{arrows.meta,bbox}
\usepackage{adjustbox}

\jname{}
\jinfo{}
\providecommand{\footmark}{}

\runningtitle{Towards Fully Automated Peer Review?}
\runningauthor{Schindler et al.}

\begin{document}
\title{Towards Fully Automated Peer Review? Evidence from ICLR 2026 on How LLM Use Is Reshaping the Knowledge Politics of Peer Review Processes}

\author{Juni Schindler\thanks{Corresponding author: \email{juni.schindler@uzh.ch}}$^{,1}$, Goda Klumbytė$^{2}$, Matthew Fuller$^{3}$, Alexandre Bovet$^{1,4}$}

\affilblock{
  \affil{Department of Mathematical Modeling and Machine Learning, University of Zurich} %
  \affil{Department of Artificial Intelligence and Human Interfaces, University of Salzburg}
  \affil{School of Media, Communications and Cultural Studies, Goldsmiths, University of London}
  \affil{Digital Society Initiative, University of Zurich}
}

\maketitle

\begin{abstract}
We are witnessing a rapid LLM-driven transformation of the peer review system, whose texture our paper seeks to map at different scales, connecting it to broader questions of knowledge production: how does the use of LLMs transform practices of peer review and how do LLM-generated reviews impact epistemic power, epistemic diversity, and working conditions in peer review? Using the ICLR 2026 conference as a case study, our transdisciplinary and mixed-methods approach combines critical theoretical enquiry, a qualitative interview study with participants and a quantitative analysis of the entire peer review process available on OpenReview. Woven together following data feminist principles, our results show: 1) LLM use to be widespread and affecting almost every aspect of reviewing, from writing support to understanding and verifying correctness, but also that practices are still emerging and characterised by contradictions; 2) that intensification of LLM use in peer review poses a risk of monopolising epistemic power in the few companies that provide their infrastructure, with LLM-generated reviews giving significantly higher reviewer scores; 3) a collapse of semantic variability in LLM-generated reviews, together with a shift towards technocratic language focused on benchmarking and less on understanding, leads to a loss of epistemic diversity; and 4) that LLM-generated reviews create a higher workload for authors, while at the same time leading to reduced engagement in the discussion phase by the reviewers themselves. More broadly, changes to peer review brought about by LLMs raise once again the question of the composition of knowledge and power in a way that cannot be fully answered by even the best chosen prompt, but only by processes of recomposition, and even conflict, that reshape the capacity to ask questions, and to carry out research and reviewing. 
\end{abstract}


\maketitle

\section{Introduction}

The peer review process of the 2026 \textit{International Conference on Learning Representations} (ICLR) was riddled with scandals: from a leak in the conference management system OpenReview, which disclosed thousands of reviewer names, to a flood of peer reviews generated by \textit{large language models} (LLMs). With 21\% of peer reviews estimated to be fully LLM-generated, ICLR, one of the most prestigious international AI conferences, has been hit by the impact of generative AI in an unexpected way~\cite{naddafMajorAIConference2025}. While LLMs were permitted for light editing of reviews at ICLR 2026, fully LLM-generated reviews with false claims or references were considered code-of-ethics violations~\citep{iclr2026programchairsICLR2026Response2025}. The conference organisers promised a crackdown on LLM-generated reviews, %
but the controversy created left many researchers deeply frustrated, and questioning the future of peer review. 

There is, of course, a degree of irony in this story, but it also brings to the fore epistemic ruptures that threaten peer review as an important pillar of academic knowledge production. Peer review practices have emerged over several centuries and are not stable but changing and adapting constantly~\cite{moxhamRoyalSocietyPrehistory2018,baldwinCredibilityPeerReview2015}. However, the introduction of LLMs for automating parts of peer review is rather abrupt and the ICLR 2026 peer review process serves as a natural experiment of historical significance for AI research, and computational linguistics more specifically. 
Firstly, it showed the strong impact LLMs have on peer review practices for the first time~\cite{naddafMajorAIConference2025}. Secondly, all author-reviewer exchanges are publicly available on OpenReview~\cite{soergelOpenScholarshipPeer2013}. Based on this case study, previous research showed that LLM use in peer review threatens epistemic diversity and opens possibilities for gameability of paper acceptance in ICLR 2026~\cite{baumannStopAutomatingPeer2026}, leading others to argue that LLMs should be used primarily by authors, not reviewers, to improve and check claims in their own paper~\cite{singhPositionAIShould2026}. Following the fast improvement of LLM capabilities, more recent work found evidence that LLM-generated reviews surpass the quality of human-written ones according to the ratings of former editors of major journals~\cite{kingAIArticleReviews2026}.  The promise of LLM use in peer review (and research in general) is that of more efficiency, improved quality and better-structured reviews, among others~\cite{laignelotLargeLanguageModels2026,leeRoleLargeLanguage2025,liUnveilingMeritsDefects2025}, and many publication venues indeed do not entirely forbid their use~\cite{wangCrossDisciplinaryAnalysisAI2026}. 

In the ``Fully Automated Luxury Communism'' manifesto, \citet{bastaniFullyAutomatedLuxury2019} suggests that contemporary technologies and technological infrastructures, while currently used to further neoliberal exploitation, could be redirected towards more socially equitable ends (indeed to build a fully automated luxury communist society, as it were). While the manifesto has been critiqued as being too optimistic at best and wilfully ignorant of environmental devastation at worst, it nonetheless raises a question of what kind of worlds are built with and through technological development. In a similar vein, one could ask whether ``fully automated peer review'' that enhanced collaboration amongst researchers might be possible and desirable, and what it might require. We might also ask where the ``luxury'' part went, as LLMs are integrated into workflows. Some opinions in favour of at the very least heavily ``collaborative'' peer review have been expressed, if not always fully automated, some rightfully pointing out that the ``traditional'' peer review has never really been fair and equitable to begin with either (see \citet{irfanullahEndingHumanDependentPeer2023, brainardReadyRobotReviewers2026, mannAIFutureAcademic2026}). 

This moment of transition and the opportunity for a natural experiment that it provides has significant ethical and political dimensions and we attempt to draw these out from analyses of the event and the accounts of the scientific workers involved.

\subsection{Contributions and Outline}

Our paper not only captures a specific moment (ICLR 2026) but extrapolates and connects our findings to broader trends in peer review using a transdisciplinary approach, drawing from both the humanities and social sciences (cultural studies, philosophy of science, feminist science and technology studies) and computational sciences (computational social science, statistics and computational linguistics). 
In particular, our aim is to investigate the shifts that are taking place within peer review due to the introduction of LLMs by resisting either only identifying acceptable and problematic uses and their impact, or only theorising epistemic practices and socio-political developments of which peer review is part. Instead, we seek to bring these fields together to address the imbrications of power and knowledge via empirical qualitative and quantitative investigations of peer review practices and the epistemic impacts of these practices. 

In Section~\ref{sec:theory}, we root our research questions (RQs) in the fields mentioned above to ask: how does the use of LLMs transform \textit{practices of peer review} (RQ1) and how do LLM-generated reviews impact \textit{epistemic power} (RQ2), \textit{epistemic diversity} (RQ3) and \textit{working conditions} in peer review (RQ4). Our questions speak to the broader field of examining bias and fairness in computer science~\cite{mehrabiSurveyBiasFairness2021} by focusing on the political implications of peer review practices.

To address our RQs, we use a mixed-methods approach described in Section~\ref{sec:methods} that combines a qualitative interview study with participants of the ICLR 2026 conference, conducted on-site, and a quantitative analysis of the entire peer review process available on OpenReview. Our results, presented in Section~\ref{sec:results}, then weave together from qualitative and quantitative insights. We find that the use of LLMs is widespread and impacting almost every aspect of reviewing, from writing support to understanding and verifying correctness, but practices are not yet settled and characterised by contradictions. The intensification of LLM use in peer review poses a risk of monopolising epistemic power in the few companies that provide their infrastructure, which can have effects on reviewing decisions with LLM-generated reviews giving significantly higher reviewer scores. We also observe a loss of epistemic diversity as measured by a collapse of semantic variability in LLM-generated reviews and a shift towards a more technocratic language, e.g., focused on benchmarking and less on understanding. Finally, our results show that LLM-generated reviews create a higher workload for authors, indicated by significantly longer author responses, while at the same time leading to reduced engagement in the discussion phase by the reviewers themselves. 

Our results seem to draw a rather bleak vision of machinic peer review, one without ``humans in the loop''. However, we argue in Section~\ref{sec:discussion} that this figure has always been flawed, since it designs the human as ideally isolated, neglecting their production within wider processes of subjectivation. We note that LLM technologies, given the right data structures, interfaces, and ownership and governance structures, could form grounds for different configurations. One example to conjecture with is that, rather than following its highly capitalist form, as in the Silicon Valley version of AI, LLMs could also form exemplary communist objects from which a fully automated peer review might benefit, as a means of further developing science as a collaborative project.

The mixed-methods approach of our paper follows data feminist principles~\cite{dignazioDataFeminism2020} that encourage qualitative-quantitative mixing as a way to investigate not only what practices (in this case of LLM use in peer review) exist and how their impacts could be evidenced statistically, but also to illuminate how these practices are narrated and understood by those who engage in them. %
Here we also follow %
\citet{ginzburgMicrohistoryTwoThree1993} to focus not just on grand narratives but on the small-scale actions and thoughts---trivial errors, passing phrases, minor details---that often defy quantitative approaches,\footnote{All em dashes in this paper are human-written.} or, conversely, are brought to the fore by them, in their ability to truffle for ``discarded information'' and ``marginal data'' \cite[p. 91]{ginzburgCluesMythsHistorical2013}. In particular, we focus on our case study as a ``Petri dish'', wherein the processes of broader changes in technologically-mediated research practices (and specifically peer review practices) can be observed in the accounts made by participants and, asymmetrically to this, in the analyses of the papers submitted to the conference and their reviews. 

\section{Theory}\label{sec:theory}

We derive RQs from cultural theory and philosophy of science, including feminist science and technology studies, as mentioned above. This can be seen as part of a broader orientation towards the posthumanities~\cite{braidottiTheoreticalFrameworkCritical2019}, an approach to humanities whereby research is developed in a transdisciplinary manner through the articulations of problems that necessitate transversal forms of enquiry~\cite{ klumbytePosthumanConvergencesTransdisciplinary2025}. The imbrication of technologies, such as LLMs, into social processes, such as practices of knowledge production and research, is a characteristic example of such problems in that it calls upon multiple kinds of questioning for adequate address~\cite{fullerCounterForensicAuditTrail2019}. We thus bring forth in this section four perspectives in which we root our research questions, namely: historical perspective on the lineages of peer review, %
epistemic power and its operations through peer review, %
epistemic diversity, and the question of working conditions in peer review. The combination of these perspectives allows for seeing peer review and the changes that LLM use introduces not as a simply technological, sociological, or scientific practice question, but as a domain where change is necessarily hybrid and impacting multiple levels. 

The transdisciplinary nature of this study poses somewhat of a challenge in terms of classical paper structure, as theorising and producing broader socio-political interpretations 
is a research result in its own right in cultural studies and philosophy~\cite{horkheimerTraditionalCriticalTheory2002}. Thus, we ask readers to bear in mind that while our research questions are \textit{rooted} in theory, the way this theoretical background is formulated should be understood as part of the research contribution of this paper. 

\subsection{Historical Lineages of Peer Review}\label{sec:theory_history}

The present range of systems of what has become known as peer review was formalised in the 1970s \cite{baldwinCredibilityPeerReview2015} but has a longer prehistory in which ``the processes of evaluation prior to publication in scientific periodicals have been startlingly various, and only gradually accrued the functions now routinely attributed to peer review''~\cite[p. 865]{moxhamRoyalSocietyPrehistory2018}.
Developing notions of scientific rigour, the gradual professionalisation of fields, the instrumentalisation of science as technology, different constructions of valuations of research, and variant publishing practices across disciplines %
each with a range of criteria for argumentation and evidence, alongside wider debates around the sources and ownership of knowledge have all played their part \cite{cetinaEpistemicCulturesHow1999}. 

So-called ``traditional'' peer review now largely consists of a double- or single-anonymised process, with reviewers drawn from the same or related fields. It is part of a wider meshwork of systems of review, such as those for tenure or promotion, for research grant applications, or the award of fellowships, that calibrates much of academic life, making it a collective enterprise, with all the flaws, foibles and advantages that this entails. Indeed, review is also understood differently in this regard, as a Darwinian survival of the fittest~\cite{smaldinoNaturalSelectionBad2016}, as a process of feminist care \cite{murshidFeministEthicsPeer2026,mountzSlowScholarshipFeminist2015}, of autopoietic self-regulation~\cite{luhmannModernityScience1994}, as a site of Machiavellian struggle \cite{latourLaboratoryLifeConstruction2013}, and so on. In turn, different understandings of the purpose and mechanisms of review play out in individual acts of review and in the policies of journals and conferences. 

The rise of the Open Access movement transformed peer review through new web-based reviewing systems, which addressed concerns around the bias, efficiency and attribution issues of ``traditional'' peer review. The spread of the collaborative web after the first dot-com crash in 2000 triggered the development of systems for `user-generated content' to be `reviewed' using automated or participatory forms of collaborative filtering. Other systems developed at that time also emphasised collective writing, editing, and annotation. Early examples include Wikipedia, built on earlier wiki software~\cite{cunninghamWikiWikiWeb1995}, and various systems for developing multiply-annotated and collaborative texts~\cite{spencerAuthorReaderText2011} or documentaries~\cite{gaudenziLivingDocumentaryRepresenting2013}.  The same period also saw version control systems for software development, such as Git, put into use. Each of these entailed different patterns for the development, review and publication of different kinds of text or other forms of structured information.

In scientific and broader academic publishing, open review gathered momentum over the course of the early 21st century, with a number of initiatives, including major publications such as the British Medical Journal and Nature, developing versions of the process. Connected to this wider rise in open-access academic publishing, another important web-based system is the OpenReview platform started in 2013~\cite{soergelOpenScholarshipPeer2013}. It provided the reviewing infrastructure for the ICLR conference of that year and was designed as an open scholarship platform that facilitates different reviewing processes for multiple venues. Since then, OpenReview has emerged as a leading reviewing infrastructure for computer science conferences, hosting not only ICLR but most other prominent machine learning conferences, too. From the beginning, data collection on OpenReview was desired so that researchers could investigate the consequences of different reviewing policies. 

As the above brief overviews indicate, peer review as a practice can take different forms and is something that continues to change. Such changes are not necessarily self-consistent or `progressive', however, and require critical analysis. One way in which the practice of peer review is changing now is with the automation of review processes through the use of LLMs, and ICLR 2026 serves as a watershed moment of this transition. Zooming in on the ``community of practice'' that was engaged in the peer review process of ICLR helps us to understand the changes in peer review more broadly. Hence, our first research question is:

\textbf{RQ1:} How does the use of LLMs transform practices of peer review?

\subsection{Epistemic Power in Peer Review}

Knowledge and power are intimately interwoven but are not coterminous~\cite{nietzscheGenealogyMorality2007}.  Contemporary politics, indeed, shows that the exercise of power can be radically divorced from knowledge. The term \textit{epistemic power} describes the intersection of these terms as both power over the production of knowledge and power as the production of knowledge. Peer review is a particularly interesting combination of these forms in that it both constitutes part of the formation of knowledge, but also supervenes on such production through the structuring of processes for the formation and testing of knowledge that further shape it, both intimately and systematically. Further, epistemic power is constituted by struggles over what can be said to constitute knowledge in the first place, including, for instance, relations of coloniality~\cite{quijanoColonialityPowerEurocentrism2000}.

Epistemic power in the case of ICLR in 2026 includes the capacity to define the rate at which knowledge-work occurs, the way it is done, and the terms of reference through which it must pass in order to qualify for participation in the process. It is also the capacity to determine what constitutes knowledge or a statement of significance. Epistemic power in this case also blurs the difference between thinking and processing or calculation. Works that achieve publication in the proceedings of ICLR are highly regarded in computer science and academia more broadly due to the high citation impact of the conference. Hence, peer review works as a kind of gatekeeping mechanism for knowledge.  Indeed, as we observed in Section~\ref{sec:theory_history}, %
peer review also changes in order to respond to various crises in knowledge. One of the empirical objects of our study, the OpenReview platform, is an attempt to deal with such problems in a transparent 
manner~\cite{soergelOpenScholarshipPeer2013}.

To complicate matters, epistemic power entails the capacity to know in certain ways under specific conditions, but also that to have epistemic power is to enjoy the capacity of being taken credibly~\cite{stengersHypnosisScienceMagic2025}. In this article, we adopt quantitative and analytical methods that have historically shaped the nature of scientific and political power alongside critical theoretical concerns that are often firewalled from consideration in those domains. There is a delicate reflexivity forced in these conditions in which the ways of knowing that we study are also being affected by their own methods.

As LLMs increasingly become what \citet{latourReassemblingSocialIntroduction2005} calls an ``obligatory passage point'' in the formation of texts, such questions become more pressing. The felt obligation to use LLMs is something explored further in our fieldwork below. With this comes a delegation of epistemic power to the LLM systems, which at present tend to be those owned by a tiny number of predominantly US-based capitalist companies that, even assuming ``good faith'', which is an optimistic prognosis, cannot possibly express the sheer range of cultures across the world. As a result, the epistemic norms set by those machines come to predominate.  Here, there is a convergence of epistemic power and the question of epistemic diversity (see  Section~\ref{sec:theory_diversity}).  Furthermore, such predominance has, in terms of its material form, direct consequences for the latter. Given the ecological costs of the rapid roll-out of LLM technologies under the time pressures of investment, there is an active deletion of the conditions of possibility of other cultures through, \textit{inter alia}, devastations of forests, misuse of water, and increasing demand on fossil fuels, and pressure to regard these as incalculable externalities.  Such conditions are relevant to the question of epistemic diversity too, since some forms of knowledge, including indigenous ones, are grounded in understanding such things as forests and water as participants in cultures and bearers of knowledge~\cite{kohn2013forests}.  Significantly, in the context of writing a text such as this, many of the things that are so deleted do not fit into the formats of what can be cited, so our own epistemic devices also fumble in expressing them well.

With the rise of LLM use in peer review, there is a risk that decision-making may be delegated towards a small number of corporate LLMs. While peer review has previously been distributed among thousands of reviewers, the introduction of LLMs into peer review can concentrate the epistemic power exercised during peer review in an unprecedented manner. Hence, our second research question is:

\textbf{RQ2:} How does LLM use change the formation of epistemic power in peer review?

\subsection{Epistemic and Linguistic Diversity in Peer Review}\label{sec:theory_diversity}

An important factor in the development of knowledge is not only the capacity to bring different perspectives to bear upon problems but also to recognise how such perspectives shape the way that problems are known. Thus, an important way in which power and knowledge are shaped is via the question of \textit{epistemic diversity}. Here, we mean this in terms of the capacity to grapple with thinking, knowing, and experiencing in ways that draw on different ideational resources and imaginaries and that also maintain this capacity as an open experimental question.
As the technologies of computation increasingly shape the development of knowledge, interleaving with it and texturing it at every stage in its gestation, development, formulation and circulation, the question of the epistemic formation of such technologies becomes crucial~\cite{flusserDoesWritingHave2011}. Computing is too often seen as a transparent and neutral medium in which problems, properly understood and correctly phrased, can be resolved. The world just needs to be prompted in the right way.

At variance to this are perspectives that register the ways in which computing, and LLMs in particular, are active agents shaping what can be known and how. As something developed under particular geopolitical and economic conditions, LLMs tend to reinforce what is deemed to be ``normal''~\cite{goriunovaIdealSubjectsAbstract2025}. Even guardrails, however appropriate they might be, statistically reinforce certain kinds of knowing and knowing subjects, where ``ethics'' often channels corporate risk assessment rather than anything truly ethical. The perfunctory tick-boxing version of ethics looks idyllically easy, but is also a misdirection. A more credibly ethical process requires a profound and questioning encounter with the self, the world and others~\cite{deleuzeSpinozaPracticalPhilosophy1988}. Such encounters, in their difficulty and inability to be compressed into an algorithm, would also allow for a more developed recognition of computing as a medium with strong epistemic and metaphysical tendencies.

One important contribution to thinking the problem of epistemic diversity together with that of the design of technology has been made by \citet{huiQuestionConcerningTechnology2016} through the notion of cosmotechnics. Briefly put, cosmotechnics denotes the understanding of the ways in which cultures are partially built through particular technologies, and how they embed, sustain and enforce particular cosmologies or understandings of the world. 
What, as an example, in terms of peer review, is the ontology of the work?  Do we see the range of kinds of labour that go into a paper and its review, and how is what is cast as inside or outside of the process experienced and understood?  When it comes to the use of LLMs to carry out such work, the cosmotechnical formation is even wider, since they build on a massive pillaging of the written word as accumulated over centuries, including decisions about what has been excluded from and effaced by it.

To sustain the question of epistemic diversity then means to probe the formation of knowledge and knowledge machines at a number of levels, but also to subordinate the seeming ease and facility provided by a technology, such as LLMs, to more fundamental questions. Epistemic diversity is sometimes evaluated through the range and kind of resources that are called upon to make an argument. Black feminist and feminist critiques of citation politics provide an important resource here~\cite{diacriticsVol48No2020, collinsBlackFeministThought1990a}. More broadly, that the cultural norms of one gender, race, class, nation and so on have frequently been taken as a universal transcendent form is a key insight of decolonial theory and anticolonial thought~\cite{riveracusicanquiChixinakaxUtxiwaPractices2020, escobarPluriversalPoliticsReal2020, fanonBlackSkinWhite2021}. That this transcendent often appears in the guise of ``science'', with scientists along with missionaries coming in the rearguard of armies, and science being a means of designing mechanisms of subjugation means that we need to ally a political to an ethical questioning of the fruits of such knowledge. To contest the ``god trick''~\cite{harawaySituatedKnowledgesScience1988} of an objective science that undermines other forms of knowledge, it has been proposed that ``strong objectivity'' requires situated forms of knowledge that are centred in subjective and embodied experiences~\cite{hardingWhoseScienceWhose1991}, a goal not always in contradiction with AI~\cite{schindlerSituatedBayesFeminist2025}.

Some of the problems associated with LLMs and epistemic diversity are expressible in terms of the effect on linguistic diversity and the ways in which particular languages and cultures have the capacities to name and to develop certain ideas that are of significant value yet which are erased or effaced by the sheer volume and capacity of the dominant forms embodied and intensified in LLMs. The statistical structure of LLMs, built around the tiered calculation of the most likely, tends not only to simply reproduce these problems but to globalise them more efficiently through their centralisation. This leads to a loss of conceptual diversity and a thinning out of the capacity to think
~\cite{riveracusicanquiChixinakaxUtxiwaPractices2020, escobarPluriversalPoliticsReal2020,
benjaminTaskTranslator1996}. 
Furthermore, lexical, semantic and stylistic diversity tends to decrease in LLM-generated texts~\cite{wrightWhatWhoseKnowledge2026}, particularly as they are used to write full concise texts and not only provide information over varying perspectives, contributing to what 
\citet{kayEpistemicInjusticeGenerative2024} documented as ``epistemic injustice'' in generative AI. Hence, attending to linguistic diversity as one of the indicators of epistemic diversity, we ask:

\textbf{RQ3:} How do LLM-generated reviews change linguistic diversity in peer review?

\subsection{Transformation of Working Conditions in Peer Review}\label{sec:theory_working_conditions}

One of the ways to read the transition that is being undergone in AI is in relation to the changing conditions of workers in the field. Researchers, students, people working in companies are all, even when stock options, and their attendant ``tax-efficiencies'', are deployed as a form of payment, largely operating as workers; that is, people who sell their labour, however much it might also be bundled-up with their enthusiasms and hard-won expertise. Working conditions in the field are being restructured. Skills that were once solely held in the human are being abstracted and migrated into machines. This is not a matter of simple historical inevitability or of a natural ``progress'' but of the way in which capitalism, as a system that is itself mutating as conditions and technologies change, channels and shapes certain kinds of choices and not others~\cite{thompsonMakingEnglishWorking1991}. That AI offers opportunities to transform work is part of what makes it valuable, but the kinds of transformations for which it is used often say more about dominant social structures and class relations than about AI itself. 

Within this context, it is important for workers in AI to reflect on their conditions of labour.  Scientists of all kinds are usually trained to think of themselves in different terms, but whatever else they might be, they are also workers, and their working conditions are changing~\cite{cetinaEpistemicCulturesHow1999}. One of the tensions here is that the authors and reviewers at ICLR are more directly contributing to such transformations. \citet{bravermanLaborMonopolyCapital1998} %
describes how forms of quantification and abstraction worked to change physical and clerical labour, reducing the ability of workers to embody complexes of skills and knowledge, by splitting work up into enumerable parts, making individuals easier to replace and upon which greater discipline could be imposed. In the currently predominant development of AI, the analysis of sets of ``standardised motion patterns'' of the body of the worker is being replicated by sets of standardised patterns of symbols.

One of the methodological traditions we call upon here is that of \textit{workers' inquiry}. In this approach, workers discuss their conditions with their peers to collectively develop a wider understanding of their situation~\cite{marxWorkersInquiry1880, balestriniWeWantEverything2022}. In recent years, work in this mode has been used very successfully in research alongside ‘gig workers’ such as delivery drivers and call centre workers~\cite{kolinkoHotlinesCallCentre2002, cantRidingDeliverooResistance2019, woodcockWorkingPhonesControl2017, notesfrombelowIssue27Workers2026} as well as data workers, in the \textit{Data Workers' Inquiry}~\cite{Miceli2025-lw}. Our use of this approach in this article is light, since it entails only one cycle of enquiry and is not connected to organising, but the guiding questions about the recomposition of work are shared.
Many structures of knowledge in the academy, such as peer review, rely on free labour of various kinds. %
In recent years, controversies have developed about the large profits made by publishers such as Elsevier, and the way in which, subsequently, certain kinds of Open Access have been structured to support publishers but not researchers~\cite{gowersElsevierMyPart2012}. The publish or perish maxim, combined with strict adherence to certain systems of indexing and ranking of journals, has also given rise to a concern with the trivialisation of research through fixation on short-term objectives. Concomitantly, a multifaceted crisis in peer review has also shaped the field in numerous ways.

One of the critiques of LLM-generated reviews, or LLM-generated text more broadly, is that using it involves ‘cognitive offloading’~\cite{gerlichAIToolsSociety2025}, that is, that the reviewer has less thinking to do and undergoes less learning, because the review is generated out of the accumulated records of prior texts. As a result, they gradually lose the capacity to originate thought as a knowledge worker. This is a valid criticism, but what is increasingly also being found %
is the sheer immiseration of responding to long LLM-generated reviews. An example that went viral during the ICLR 2026 peer review process was the case of a reviewer who posted in reviews to several papers exactly 40 weaknesses and 40 questions for each paper, which seemed very arbitrary, laborious to respond to and were believed to be LLM-generated.\footnote{\url{https://www.reddit.com/r/MachineLearning/comments/1oyce03/d_a_reviewer_posted_40_weaknesses_and_40_questions/}} There is an expectation, from those submitting such texts in the role of reviewer, that people actually read such texts. The implicit social contract of peer review, and academic work more broadly, is being broken as the cost of writing a long and detailed review is going towards zero. We address this in our fourth research question:

\textbf{RQ4:} How do LLM-generated reviews change working conditions in peer review?

\section{Methods}\label{sec:methods}

We address our RQs in the context of the ICLR 2026 peer review process, which serves as a  natural experiment. We combine qualitative analysis of interviews conducted during the conference with quantitative analysis of the entire review process, comparing LLM-generated reviews with human-written ones.

\subsection{Qualitative Interviews during ICLR 2026}

We first detail the structure of the interviews and our qualitative analysis.

\subsubsection{Structure of Interviews}\label{sec:methods_interview_structure}

In the spirit of the workers' inquiry (Section~\ref{sec:theory_working_conditions}), we conducted 12 semi-structured 15-20 minute interviews with participants at ICLR 2026, recruited through convenience sampling on site at the Riocentro Convention and Event Center in Rio de Janeiro, Brazil, during the conference (24 to 26 April 2026): the first author, who was also a presenter at the conference, approached attendees who appeared available and invited them to take part in a short semi-structured interview, aiming for a varied mix of participants. After gaining informed consent from participants to take part in our study, interviews focused on the experience of the interviewees in several key areas in order to address our research questions (see Appendix~\ref{appx:interview_questions} for the full list of interview questions): receiving (presumed) LLM-generated reviews as an author; using LLMs in the review process as a reviewer; 
and the impact of LLM use in peer review on their wider academic or research practice. Minimal demographic information was also collected; see Figure~\ref{fig:interview_coding}~(a) and (b) in Appendix~\ref{appx:interview_coding}. We assign the code names \texttt{I1} to \texttt{I12} to our 12 interviewees, so we can uniquely refer to them in our results. %

\subsubsection{Reflexive Thematic Analysis of Interviews}\label{sec:methods_interview_analysis}

The interviews were first transcribed and then coded by the first three authors within the open-source \texttt{OpenQDA} framework~\cite{kusterOpenQDA2026}, starting with initial codes based on interview themes, and adjusting them as the coding proceeded, see Figure~\ref{fig:interview_coding}~(c) in Appendix~\ref{appx:interview_coding}. The coded segments were then analysed, relying on the reflexive thematic analysis approach \cite{braun2012thematic, braun2023toward} both in terms of surfacing information on experiences and practices that participants reported, as well as collectively interpreted by the first three authors for broader cross-cutting themes and moments that exemplify cultural-epistemic shifts with regard to peer review practices. In other words, the interview data was analysed less through a traditional sociological lens focusing on extracting experiential ``truth'' from data or quantifying reported experience, and more through a cultural studies lens of interpreting experiences and highlighting their meanings within a broader shifting epistemic context, see Table~\ref{tab:interviews}. 

\subsection{Quantitative Analysis of ICLR 2026 Peer Review Process}

Next, we describe the data and analysis steps of our quantitative analysis in detail.

\subsubsection{Data}\label{sec:methods_iclr_data}

The peer review process of ICLR 2026 was facilitated by the OpenReview platform~\cite{soergelOpenScholarshipPeer2013}. Through its API access, we collected 19,472 peer-reviewed papers and 75,800 reviews (3.89 reviews per paper). Furthermore, we collected 124,421 author responses and 15,966 reviewer responses from the interactive discussion period between 11 November 2025 (official start of the discussion) and 27 November 2025 (the date when ICLR was notified of a leak of reviewer identities~\cite{iclr2026programchairsICLR2026Response2025a}), restricting ourselves to responses to the 16,858 papers that were still under review in that period (i.e., not yet withdrawn or desk-rejected). Note that the threaded structure of OpenReview means that each paper corresponds to a tree with the paper submission at the root and reviews, author responses and reviewer responses as nodes, see Figure~\ref{fig:interactions_summary}~(a).

\begin{table}[h!]
\centering
\small
\caption{Summary statistics for the EditLens AI-use classes of reviews submitted during ICLR 2026, and number of papers corresponding to the reviews of each class.}
\label{tab:editlens_review_classes}
\begin{tabular}{lrrrr}
\toprule
 & \multicolumn{2}{c}{Reviews} & \multicolumn{2}{c}{Corresponding papers} \\
\cmidrule(lr){2-3} \cmidrule(lr){4-5}
EditLens classes of reviews & $N$ & \% & $N$ & \% \\
\midrule
Human-written & 32,938 & 43.5 & 16,631 & 85.4 \\
Lightly LLM-edited & 16,648 & 22.0 & 11,642 & 59.8 \\
Moderately LLM-edited & 7,082 & 9.3 & 6,056 & 31.1 \\
Heavily LLM-edited & 3,233 & 4.3 & 3,017 & 15.5 \\
LLM-generated & 15,899 & 21.0 & 11,319 & 58.1 \\
\midrule
Total & 75,800 & 100.0 & 19,472 & 100.0 \\
\bottomrule
\end{tabular}
\end{table}

Additionally, we use EditLens AI-detection metrics~\cite{thaiEditLensQuantifyingExtent2026} for the collected papers and reviews provided by Pangram Labs: for each paper, the estimated fraction of LLM use from 0 to 1, and for each review $r_i$ a class label $y_i$ that measures the fraction of LLM use (human-written, lightly LLM-edited, moderately LLM-edited, heavily LLM-edited and LLM-generated), see Table~\ref{tab:editlens_review_classes}. In this paper, we mostly compare human-written and LLM-generated reviews, sometimes referred to as ``human reviews'' and ``LLM reviews'' for brevity. EditLens reports state-of-the-art performance on AI-use classification (macro $F_1$ score 90.4)~\cite{thaiEditLensQuantifyingExtent2026}, and the AI-detection metrics we use here were independently validated by \citet{baumannStopAutomatingPeer2026} using author complaints.

\subsubsection{Linguistic Features}\label{sec:methods_linguistics}

As basic descriptive statistics, we measure verbosity (number of characters), average word length (letters per word) and the lexical richness (type-token ratio) for each human-written and LLM-generated review, using only the reviews from papers that have reviews from both classes. Furthermore, we compare the vocabulary growth curves for the two classes~\cite{baayenWordFrequencyDistributions2001}, measured by the encountered number of distinct words as a function of the number of words read, when reading all the reviews of one class in a random order (and averaged over 15 permutations)~\cite{gotelliQuantifyingBiodiversityProcedures2001}.

We are then interested in measuring to what degree reviews refer to one of three concepts: (i) LLM technologies, (ii) benchmarking and (iii) understanding. We compiled lists of representative keywords for each concept and expanded the dictionaries with the LGDE method~\cite{schindlerLGDELocalGraphbased2025}, see Appendix~\ref{appx:linguistic_features} for details. To measure the prevalence of each concept, we then count the number of associated keyword matches in each review, per 100 words.

Additionally, to analyse the distinctive vocabulary of human-written and LLM-generated reviews (for the papers that received reviews from both classes), we compute the likelihood ratio (LR)~\cite{vanderhelmApplicationBayesTheorem1979} for words $w$ that appear in at least 2\% of the reviews $r_i$ of either class. The LR for a word $w$ is defined as
\begin{equation}\label{eq:LR}
  0\le \mathrm{LR}(w) = \frac{\mathbb{P}[w \in r_i \mid y_i = \text{LLM-generated}]}{\mathbb{P}[w \in r_i \mid y_i = \text{human-written}]},
\end{equation}
where values larger than 1 mean that $w$ appears more often in LLM-generated reviews and values smaller than 1 mean that $w$ appears more often in human-written reviews. We then focus on those words that have the highest and lowest LR values. %

Finally, to measure the homogeneity of reviews, we compute TF-IDF document embeddings~\cite{saltonTermweightingApproachesAutomatic1988} for each review and compare reviews within and among the two classes using cosine similarity. %

\subsubsection{Statistical Tests}\label{sec:methods_tests}
To control for differences across papers, we apply the Wilcoxon signed-rank test~\cite{wilcoxonIndividualComparisonsRanking1945} on pairs of LLM-generated and human-written reviews from the same paper, using the $N=9{,}071$ papers with reviews from both classes. Only when pairing reviews is not possible, do we use the Mann-Whitney U-test~\cite{mannTestWhetherOne1947} to compare measures across two unpaired sets of reviews or Fisher's exact test for two-by-two contingency tables. In all cases, we use two-sided tests. We report the difference between groups (relative or absolute) and effect sizes consistent with the tests (rank-biserial correlation or odds ratio). Furthermore, we use the Benjamini-Yekutieli method~\cite{benjaminiControlFalseDiscovery2001} to correct for multiple hypothesis testing among three families of tests focused on: (i) review scores (Table~\ref{tab:scores}), (ii) linguistic features (Table~\ref{tab:linguistics}) and (iii) engagement metrics (Table~\ref{tab:interactions}). To report the corrected $p$-values we use the following notation convention: * means $p<0.05$, ** $p<0.01$, *** $p<0.001$, **** $p<0.0001$ and n.s.\ not significant.

\section{Results}\label{sec:results}

Our results are structured along the four RQs formulated in Section~\ref{sec:theory}. Following data feminist principles, our interview data is used to re-embody or challenge solely statistical results by offering a multiplicity of perspectives~\cite{dignazioDataFeminism2020}. 

\begin{table}[h!]
\centering
\footnotesize
\setlength{\belowcaptionskip}{6pt}
\setlength{\tabcolsep}{5pt}
\setlength{\aboverulesep}{0pt}
\setlength{\belowrulesep}{0pt}
\setlength{\extrarowheight}{2pt}
\renewcommand{\arraystretch}{1}
\caption{Overview of qualitative findings from our 12 interviews, conducted during ICLR 2026, on the use of LLMs in peer review, with sites of contradiction and tension. %
The numbers in brackets in the Findings column indicate which interview contains said findings.
}
\label{tab:interviews}
\begin{tabularx}{\textwidth}{@{}L{0.32}|L{2.03}|L{0.65}@{}}
\toprule
\textbf{Category} & \textbf{Findings} & \textbf{Sites of contradiction/tension} \\[2pt]
\midrule

\textbf{(a)} Use in own reviewing
&
\textit{Writing support}: polishing/structuring (6,~9); tone and wording, e.g., making reviews ``kinder'' (10) or ``more readable'' (8); proofreading (9); general language support (1,~7,~12), e.g., for non-native speakers

\textit{Understanding and information processing}: explaining sections/concepts of the paper (3,~5,~8,~9,~11,~12); summarising, e.g., the appendix (11); background on unfamiliar fields (2,~3,~9,~10,~11); finding missing references (9)

\textit{Verifying correctness:} fact checking (12); code checking (9); checking mathematical proofs (2, 5)

\textit{Generating reviews:} from scratch as a reference (5,~6), or from reviewer notes (8)
&
Writing the review oneself while delegating many writing tasks to LLMs

Using LLMs for tasks that do or do not require accuracy
\\[2pt]
\midrule

\textbf{(b)} Reported benefits
&
\textit{Understanding and positioning the paper}: identifying related work (2,~9) or gaps (9); assessing novelty (9); double-checking claims (2,~3,~5); explaining obscure points or areas outside the reviewer's expertise (2,~3,~9,~10,~11)

\textit{Technical parts of reviewing}: summarising papers (2,~4); spelling/grammar (1,~5,~7) and bibliography checks (7); faster writing (3,~8) and understanding (3,~5,~12)

\textit{Writing process}: modulating tone (10); communicating ideas more clearly (8,~10); feedback on the review's quality (8)
&
\spanningcell{%
 Relying on LLMs where expertise is lacking, although they can hallucinate or be wrong

 Faster reviewing/writing, but a higher volume of work

 Using LLMs to understand/situate papers, although they can misunderstand them
}
\\[2pt]
\cline{1-2}

\textbf{(c)} Reported risks
&
\textit{Low-quality reviews:} misunderstood papers and claims (5,~11); shallow, generic reviews (2,~4,~5); confirmation bias and inaccuracy (2,~4,~12); overconfidence (12)

\textit{Long-term harm to reviewers:} loss of creativity (1); increased/decreased cognitive effort (1)

\textit{New LLM-specific risks:} reviewers losing agency over the review (3,~4,~8,~12); ``hallucinations'' (3,~10); prompt injection hidden in papers (11); loss of ``human touch'' (1)

\textit{Harm to authors:} frustration at receiving LLM reviews (12); less useful, as authors can generate one themselves (9); less trust in reviews (10)
&
\\[2pt]
\midrule

\textbf{(d)} Indicators of LLM reviews
&
\textit{Detection tools:} EditLens (2,~6), other tools (5)

\textit{Tone and style:} very descriptive (4); verbosity (10); complex wording (10); more technical (10); very confident (3)

\textit{Formatting}: bullet points (10), em dashes (10)

\textit{Clarity/specificity:} not fitting the paper's topic (9); generic or high-level (4,~9,~10); overly specific comments (6) or seemingly very high-level knowledge of the field (3)

\textit{Content:} more accurate (3,~12); self-contradictory (5,~7); obscure, random or very recent references (3); ``hallucinated'' facts about the paper (5); ``correcting'' the paper's citations (10)

\textit{Workload:} too many requested changes (1, 12); requested experiments too extensive for the revision period (1); comparisons to unrelated work~(9)
&
Too specific -- too generic

Too much awareness -- too little depth of understanding

Perceived ``goodness'' and ``usefulness''

\\[2pt]
\bottomrule
\end{tabularx}
\end{table}

\subsection{Changing Practices of Peer Review}\label{sec:results_practices}

While the sample for our qualitative interviews was a small convenience sample (Section~\ref{sec:methods_interview_structure}), we argue that, particularly through a cultural studies methodological lens (Section~\ref{sec:methods_interview_analysis}), what emerges is a snapshot of a situation that exemplifies ongoing shifts in the epistemic and academic labour practices of peer review as they meet LLMs. The results thus provide a glimpse into emerging practices and normative ideas around LLM use in peer review processes, as well as attempts at distinguishing between LLM-generated and human-written reviews, thus addressing RQ1 directly. Here we briefly summarise the results of the interviews presented in Table~\ref{tab:interviews}. We will describe sites of contradiction across the findings in Section~\ref{sec:discussion_contradictions}. 

Respondents reported using LLMs in their own review practice for several purposes (Table~\ref{tab:interviews}~(a)). First, for purposes of writing support, which include help with polishing and structuring the review, generating recommendations for tone and wording (e.g., to make reviews sound ``kinder'' or increase readability), proofreading and general language support (particularly for non-native speakers). Respondents also use LLMs for tasks related to understanding and information processing, namely, they report asking LLMs to explain specific concepts or whole sections of the papers they are reviewing, summarising (e.g., parts of papers such as appendices), providing background information about specific fields, or finding references. Verifying correctness was another way respondents used LLMs, namely for fact, code, and mathematical proof checking. Finally, some reviewers mentioned using LLMs to generate reviews, either from scratch as a reference point to be used for their own reviews, or from their own notes. 

Regarding the benefits and risks of using LLMs in the review (Table~\ref{tab:interviews}~(b) and (c)), participants reported both risks and benefits for their own individual practice, as well as normative ideas around how LLMs should be used in the field according to them. Support from LLMs in understanding and positioning the paper was considered beneficial, particularly noting that LLMs can help identify related work or research gaps, address novelty, double-check claims, and explain obscure areas or those parts where reviewers' own expertise was lacking. Support with technical parts of reviewing was another category of benefits, especially LLMs' capacity to summarise the papers, help with spelling, grammar, bibliographical checks and surface understanding, which then allows for faster writing overall. Support with the writing process was also considered beneficial, particularly the support in modulating tone, communication clarity and feedback on review quality. Respondents suggested that risks of LLM use in the review process included the risk of ``low-quality'' (but still overconfident) reviews as a result of LLMs, and thus also humans, misunderstanding the papers, shallow engagement with the paper and thus very generic reviews and risks inherent in confirmation bias and inaccuracy. Some long-term harms to reviewers have also been named, such as overall damage to reviewers' creativity as well as too much or too little cognitive effort. New LLM-specific risks have been indicated, such as loss of agency over the review, the risk of errors (aka ``hallucinations''), prompt injections and overall loss of ``human touch''. Harm to authors is another category of reported risks, namely frustration, lack of usefulness (as presumably authors could themselves just ask an LLM to review their paper), and diminishing trust in reviews.

We were also interested in how respondents know or judge whether reviews were LLM-generated or not, see Table~\ref{tab:interviews}~(d). They reported a variety of criteria for judgement: using AI detection tools, judgements based on tone and style (descriptive, verbose, using many complex words, more technical, more confident); punctuation and formal structural elements (such as em dashes and bullet points); the clarity and/or specificity of the review (with different respondents suggesting that overly specific review comments indicated use of LLMs, whereas others suggested that very generic reviews indicated LLM use, alongside use of obscure references, not fitting the topic). Judgements were also based on content (indicators for LLM use included higher accuracy, others said they were more self-contradictory, quoting random or very recent references, creating facts about the paper that did not exist or erroneously ``corrected'' citations), and, finally, workload-related indicators were mentioned as well (too many changes requested would be considered a result of LLM use, as did requesting revisions that were too extensive or requesting comparisons to unrelated work). %

\subsection{Shifts in Epistemic Power}\label{sec:results_power}

To analyse shifts in epistemic power (RQ2), we turn to our quantitative data covering the peer review process of ICLR 2026, see Section~\ref{sec:methods_iclr_data}.

\begin{table}[h!]
\centering
\small
\caption{Statistical tests for differences in acceptance rates, paper AI use and reviewer scores with significance based on corrected $p$-values. Effect size refers to the odds ratio for Fisher's exact test and the rank-biserial correlation otherwise. We compare \textbf{(a)} papers with only human-written reviews against papers with at least one LLM-generated review, \textbf{(b)} accepted against rejected (including withdrawn and desk-rejected) papers, and \textbf{(c)} human-written against LLM-generated reviews of the same paper.}
\label{tab:scores}
\begin{tabularx}{\linewidth}{@{}>{\raggedright\arraybackslash}Xlrrrrr@{}}
\toprule
Feature & Test & \multicolumn{2}{c}{Mean} & Diff. & \begin{tabular}[b]{@{}r@{}}Effect\\size\end{tabular} & Sig. \\
\midrule
\multicolumn{2}{@{}l}{\textit{\textbf{(a)} Papers by their reviews ($N = 12{,}478$--$12{,}597$)}} & \textit{only human} & \textit{LLM} & & & \\
Acceptance rate & Fisher & 0.299 & 0.272 & $-9.1\%$ & $0.875$ & n.s. \\
Paper fraction of AI & Mann-Whitney & 0.123 & 0.160 & $+30.3\%$ & $+0.131$ & **** \\
\addlinespace
\multicolumn{2}{@{}l}{\textit{\textbf{(b)} Papers by their decision ($N = 19{,}303$)}} & \textit{accepted} & \textit{rejected} & & & \\
Paper fraction of AI & Mann-Whitney & 0.096 & 0.166 & $+72.4\%$ & $+0.176$ & **** \\
\addlinespace
\multicolumn{2}{@{}l}{\textit{\textbf{(c)} Reviews of the same paper ($N = 9{,}071$)}} & \textit{human} & \textit{LLM} & & & \\
Score (0--10) & Wilcoxon & 4.058 & 4.449 & $+0.391$ & $+0.235$ & **** \\
Presentation (1--4) & Wilcoxon & 2.573 & 2.664 & $+0.091$ & $+0.147$ & **** \\
Soundness (1--4) & Wilcoxon & 2.503 & 2.615 & $+0.113$ & $+0.181$ & **** \\
Confidence (1--5) & Wilcoxon & 3.631 & 3.569 & $-0.062$ & $-0.083$ & **** \\
\bottomrule
\end{tabularx}
\end{table}

First, we observe that 21.0\% of all reviews at ICLR 2026 were fully LLM-generated (Table~\ref{tab:editlens_review_classes}), which underlines the scale at which LLMs may concentrate peer review decisions that have previously been distributed across thousands of reviewers, echoing the risk of losing agency as a human reviewer reported by several interviewees (Table~\ref{tab:interviews}~(c)). Orthogonal to this horizontal adoption of LLM use, our qualitative results also show that a vertical intensification is occurring because interviewees are already using LLMs for most subtasks of reviewing, from writing support to understanding and verifying correctness (Table~\ref{tab:interviews}~(a)). However, as all 12 interviewees emphasised they did not submit an LLM-generated review, the summary statistic from our quantitative data thus suggests that our sample is not representative in their LLM use (as the chance of finding no reviewer who submitted an LLM-generated review among 12 random reviewers is less than 6\%). Still, two interviewees reported that they use LLM-generated reviews at least as a reference for their own reviewing, and one reported generating reviews based on their own reviewer notes, see Table~\ref{tab:interviews}~(a), where the latter may be flagged as a heavily LLM-edited review by the EditLens classifier (Section~\ref{sec:methods_iclr_data}).

A second observation is that LLM-generated reviews give significantly higher overall scores (+0.39 points) as well as higher soundness and presentation scores than human-written reviews, see Table~\ref{tab:scores}~(c). Although the absolute difference in the overall score may seem small, it is 50\% of the standard deviation of the mean scores of accepted papers (mean 5.400, standard deviation 0.789), and so we expect that LLM-generated reviews can still push a paper over the acceptance threshold. However, we find that papers that received at least one LLM-generated review actually have a lower acceptance rate than papers that only received human-written reviews, although not significantly (Table~\ref{tab:scores}~(a)). One explanation for this is that LLM-generated reviews are submitted for papers that themselves have a significantly higher degree of LLM use, and that such papers have a significantly lower acceptance rate, see Table~\ref{tab:scores}~(a) and (b). Another explanation is that LLM-generated reviews give a slightly but still significantly lower confidence score, which may also affect the acceptance decision.

\subsection{Challenges to Linguistic Diversity}\label{sec:results_diversity}

To compare the epistemic diversity of LLM-generated and human-written reviews (RQ3), we measure different aspects of linguistic diversity (see Section~\ref{sec:methods_linguistics} for methodological details), which serves as a proxy for epistemic diversity as argued in Section~\ref{sec:theory_diversity}.

\begin{table}[h!]
\centering
\small
\caption{Paired Wilcoxon signed-rank tests to analyse differences in linguistic features between human-written and LLM-generated reviews, with significance based on   corrected $p$-values. }
\label{tab:linguistics}
\begin{tabularx}{\linewidth}{@{}>{\raggedright\arraybackslash}Xrrrrr@{}}
\toprule
Feature & Human & LLM & Diff. & \begin{tabular}[b]{@{}r@{}}Effect\\size\end{tabular} & Sig. \\
\midrule
\multicolumn{6}{@{}l}{\textit{\textbf{(a)} Verbosity and lexical richness of reviews ($N = 9{,}071$)}} \\
Review length (characters) & 2,854 & 3,714 & $+30.1\%$ & $+0.492$ & **** \\
Word length (letters per word) & 5.476 & 5.994 & $+9.5\%$ & $+0.958$ & **** \\
Type-token ratio (distinct words / words) & 0.535 & 0.567 & $+6.1\%$ & $+0.390$ & **** \\
\addlinespace
\multicolumn{6}{@{}l}{\textit{\textbf{(b)} Reference to concepts in reviews ($N = 9{,}071$)}} \\
LLM technologies (mentions per 100 words) & 0.524 & 0.561 & $+7.1\%$ & $+0.108$ & **** \\
Benchmarking (mentions per 100 words) & 0.935 & 1.091 & $+16.8\%$ & $+0.252$ & **** \\
Understanding (mentions per 100 words) & 0.467 & 0.372 & $-20.2\%$ & $-0.210$ & **** \\
\addlinespace
\multicolumn{6}{@{}l}{\textit{\textbf{(c)} Semantic similarity between reviews ($N = 9{,}071$; $^{\dagger}N = 895$)}} \\
Similarity to own class, other papers (cosine) & 0.047 & 0.061 & $+28.2\%$ & $+0.906$ & **** \\
Similarity within the same paper (cosine)$^{\dagger}$ & 0.273 & 0.373 & $+36.9\%$ & $+0.797$ & **** \\
\bottomrule
\end{tabularx}
\end{table}

\begin{figure}[h!]
  \centering
  \includegraphics[width=1\linewidth]{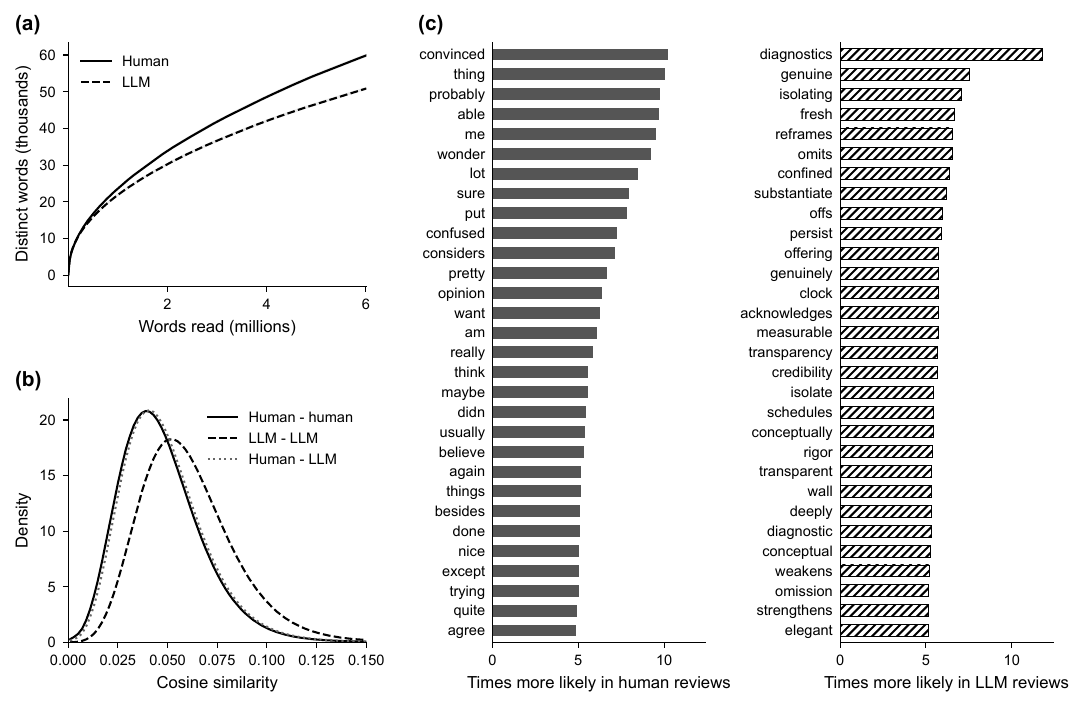}
  \caption{Linguistic differences between human-written and LLM-generated reviews. \textbf{(a)} Number of distinct words in all human-written vs.\ all LLM-generated reviews. \textbf{(b)} Cosine similarity between TF-IDF embeddings of human-written and LLM-generated reviews. \textbf{(c)} Top-30 words that are more likely in human-written and LLM-generated reviews based on LR (Eq.~\ref{eq:LR}).}
  \label{fig:linguistics_summary}
\end{figure}

First, we observe that individual LLM-generated reviews have, on average, a higher lexical richness (type-token ratio) than human-written reviews (+6.1\%) and the words used are significantly longer (+9.5\%), see Table~\ref{tab:linguistics}~(a). These patterns are confirmed by our interviewees, who also reported more complex and technical wording as indicators of LLM-generated reviews, see Table ~\ref{tab:interviews}~(d). 
Interestingly, however, taken overall, human reviews use a larger vocabulary than LLM-generated reviews (17.7\% more distinct words in the same number of words, see Figure~\ref{fig:linguistics_summary}~(a)), hinting at a compression of linguistic diversity overall. This is also reflected in the TF-IDF-based semantic similarity we computed, see Table~\ref{tab:linguistics}~(c) and Figure~\ref{fig:linguistics_summary}~(b). We find that an LLM-generated review of a paper is significantly more similar to the LLM-generated reviews of other papers (+28.2\%) than the human-written review of the same paper to the human-written reviews of all other papers. Moreover, for papers that have at least two human-written reviews and two LLM-generated reviews, the similarity between the LLM-generated reviews is significantly higher (+36.9\%). This is echoed by interviewees who say that LLM-generated reviews are often less insightful because they could generate a similar LLM-review themselves, making human-written reviews more valuable as they are less similar to each other and capture a larger diversity.

When determining the most distinct vocabulary for both classes using the LR (Eq.~\ref{eq:LR}), we find that the words most likely used by LLMs are not only longer but also more technocratic in tone, impersonal and distanced, whereas the most distinct words in human-written reviews are more personal, tentative and situated, see Figure~\ref{fig:linguistics_summary}~(c). We heard from many interviewees that they use LLMs to improve their writing or change the tone (Table~\ref{tab:interviews}~(a)), e.g., one interviewee said ``I use generative AI to make my comments sound \textit{kinder}'' (\texttt{I10}, our emphasis). Our results suggest that this could mean going from a more situated to a more disembodied language. Finally, Table~\ref{tab:linguistics}~(b) shows LLM-generated reviews refer significantly more often to LLM technologies (+7.1\%) and benchmarking (+16.8\%), while words associated with understanding are used significantly less (\textminus20.2\%), indicating that LLM-generated reviews prioritise ``hard facts'' over other forms of knowledge centring intuition or understanding.

\subsection{Impact on Working Conditions in Peer Review}\label{sec:results_work}

To investigate the impact of LLM use on working conditions in peer review (RQ4), we analyse the threaded structure of the author--reviewer exchanges on OpenReview and compare our findings to interviewee responses.

Several interviewees suggested that the high workload of reviewers may be the reason for using LLMs for reviewing in the first place. Although there is a significant difference in review submission times, with LLM-generated reviews being submitted on average 3.4 hours later (Table~\ref{tab:interactions}~(a)), this difference is small and does not sufficiently support the explanation that LLM-generated reviews were used because of running late. In particular, we do not observe a significant difference in the share of late reviews for human-written and LLM-generated reviews (Table~\ref{tab:interactions}~(a)). However, our observation that fully human-reviewed papers have a lower fraction of AI use than papers that received at least one LLM-generated review, see Table~\ref{tab:scores}~(a), offers an alternative explanation that suggests papers with high AI content are less appealing for human reviewers, and so they delegate the reviewing to LLMs.
\begin{table}[h!]
\centering
\small
\caption{Paired Wilcoxon signed-rank tests to analyse differences in author-reviewer interactions for human-written vs LLM-generated reviews, with significance based on corrected $p$-values. }
\label{tab:interactions}
\begin{tabularx}{\linewidth}{@{}>{\raggedright\arraybackslash}Xrrrrr@{}}
\toprule
Feature & Human & LLM & Diff. & \begin{tabular}[b]{@{}r@{}}Effect\\size\end{tabular} & Sig. \\
\midrule
\multicolumn{6}{@{}l}{\textit{\textbf{(a)} Submission time of reviews ($N = 7{,}886$)}} \\
Review submission (days after paper deadline) & 34.706 & 34.847 & $+0.142$ & $+0.039$ & ** \\
Late reviews (share) & 0.197 & 0.183 & $-7.1\%$ & $-0.014$ & n.s. \\
\addlinespace
\multicolumn{6}{@{}l}{\textit{\textbf{(b)} Author responses to reviews ($N = 5{,}785$)}} \\
Author responses to review (characters) & 7,582 & 8,433 & $+11.2\%$ & $+0.199$ & **** \\
Author responses to review (count) & 2.399 & 2.578 & $+7.5\%$ & $+0.181$ & **** \\
\addlinespace
\multicolumn{6}{@{}l}{\textit{\textbf{(c)} Reviewer responses to author responses ($N = 5{,}088$)}}\\
Reviewer responded to author response (share) & 0.319 & 0.248 & $-22.2\%$ & $-0.174$ & **** \\
Author responses replied to (share) & 0.159 & 0.113 & $-29.0\%$ & $-0.236$ & **** \\
\bottomrule
\end{tabularx}
\end{table}

\begin{figure}[h!]
  \centering
  \includegraphics[width=1\linewidth]{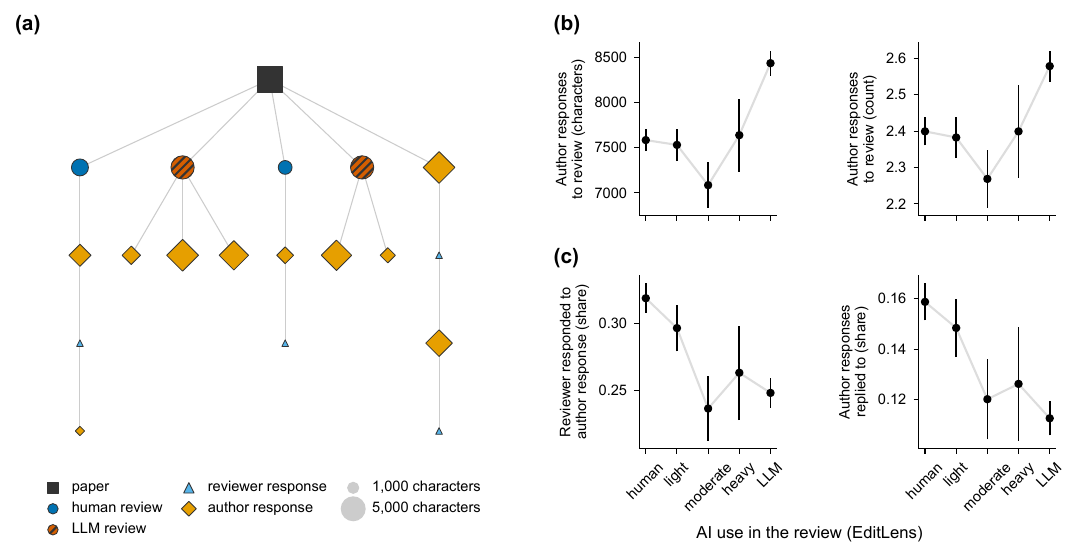}
  \caption{Differences in interactions between reviewers who submitted human-written and LLM-generated reviews. \textbf{(a)} A typical paper thread from OpenReview restricted to the period up to the leak, where there are more author responses under LLM-generated reviews but, in turn, fewer reviewer responses than under human-written reviews. Per AI-edit class (see Section~\ref{sec:methods_iclr_data}): \textbf{(b)} Number of characters and count of author responses, and \textbf{(c)} share of reviewers that responded to author responses as well as share of author responses replied to by reviewers.}
  \label{fig:interactions_summary}
\end{figure}

But what impact do LLM-generated reviews have on the working conditions of authors? LLM-generated reviews are not only significantly longer than human-written reviews (+30.1\%) but also refer more often to benchmarking as described above, suggesting that LLM-generated reviews create a higher workload for authors. And indeed, author responses are significantly longer (+11.2\%), see Table~\ref{tab:interactions}~(b) and Figure~\ref{fig:interactions_summary}~(b). This is confirmed by interviewees who reported that LLM-generated reviews often ask for many extra experiments that are hard to complete in the given time frame for revisions, see Table~\ref{tab:interviews}~(d). One interviewee explained that, as machines, LLMs ``won't consider the amount of time you have to do your experiments'' (\texttt{I1}) and another interviewee described that LLM-generated reviews ``had a very clear bias of asking for a lot of changes to the paper and to pointing out a lot of supposed mistakes that were not actually mistakes'' (\texttt{I12}).

Another effect we observe is that reviewers who submitted LLM-generated reviews are less engaged in the discussion phase of the peer review process as they respond to authors significantly less frequently (\textminus22.2\%) and also reply to fewer author responses (\textminus29.0\%), see Table~\ref{tab:interactions}~(c). In fact, Figure~\ref{fig:interactions_summary}~(c) shows that reviewer responses drop with AI use in the review. This may be explained if reviewers who use LLMs extensively gain understanding faster (Table~\ref{tab:interviews}~(b)) but less thoroughly (Table~\ref{tab:interviews}~(c)) so that following up with the authors in the discussion phase becomes harder. It might also reflect more cynical and expedient participation in reviewing, perhaps due to workload issues.

\section{Discussion}\label{sec:discussion}

\subsection{Sites of Contradiction as a Sign of a Practice in the Midst of Change}\label{sec:discussion_contradictions}

While analysing the interview data, we noticed that several sites of contradiction had emerged, by which we mean conflicting or aporetic statements either within the same or across different interviews. We read these not as a form of `hypocrisy' but as evidence of a transformation of the field that has not fully registered in the self-knowledge, or the readily given accounts, even of those who are leading in implementing the change. From a workers' inquiry perspective, this may indicate something about the nature of cognitive labour in the present, that self-knowledge is also traversed by disjunctures.

Some of the contradictions \textit{within} individual interviews emerge around topics such as responsibility, authorship and accuracy. Interviewee \texttt{I8} reports that responsibility for the review is very important to them, as is using AI responsibly: ``one has to be disciplined to not give away too much responsibility as a reviewer''. However, their definition of responsibility seems to be limited to equating it with transparency: ``one should just be transparent on how the review was created''. %
At the same time, they reported their own practice of using LLMs to help structure, clarify, and formulate their reviews. In other words, these practices pertain to processes of content creation and authorship, which sit in tension with owning responsibility for the review process. The same respondent also reports decreasing motivation in relation to LLM use 
yet this problem could not be addressed with the responsibility-as-transparency idea that the respondent endorses.
Authorship was a site of contradiction for interview participant \texttt{I7}. This participant reported that ``it doesn't matter if the review is human or AI-written, as long as it is scientific'', i.e., meaningful and logical. However, at the same time, the participant suggested that ``we should not let a lot of things be managed by generative AI that they are not experts in''. While this is not directly an obvious contradiction, there seems to be a tension between not making a difference between human and AI authorship, and yet wishing for authorship to not be so easily delegated to AI where it might lack expertise. %
Lastly, some tensions around the notion of accuracy emerged within interviews with \texttt{I3}, \texttt{\texttt{I5}} and \texttt{I11}, who highlighted that LLMs can ``hallucinate'' and misunderstand the paper, yet also reported using LLMs to ask explanatory questions about the paper (e.g., ``to understand the paper faster'' according to  \texttt{I5}). %
These tensions and contradictions are reminiscent of the `third person effect' in communication and disinformation research \cite{davison1983third,yangOthersAreMore2021}, which shows that people tend to think that others are more vulnerable to disinformation or mass media persuasion techniques than themselves.

As mentioned in Table~\ref{tab:interviews}, sites of contradiction and tension also pop up \textit{across} interviews. 
In the reported use of LLMs, the sites of contradiction include (Table~\ref{tab:interviews}~(a)): the process of writing itself, which is to say content generation (some participants report it to be a benefit, while others suggest that LLMs should not be used for plain writing of reviews), and using LLMs for tasks that do or do not require accuracy (some use it when they want to double-check or find out specific information, while all participants are also aware, and many of them highlight the risk of errors). When it comes to benefits and risks, sites of contradiction are (Table~\ref{tab:interviews}~(b) and (c)): using LLMs in domains where expertise is lacking, even though there is awareness of the capacity for errors and incorrect outputs (i.e., if someone is seeking to position a paper in the field in which they lack expertise with the help of LLMs, how might they know whether the suggested response is correct?); reported benefits of increased turn-over of reviewing and paper submission capacity, %
while there is also an increasing volume of academic work to review. %
With regards to how interviewees judge whether a review has been LLM-generated or not, contradictory criteria emerge across the reports (Table~\ref{tab:interviews}~(d)): reviews that are either ``too generic'' or ``too specific'', are suspected of being LLM-generated, and the perceived ``goodness'' or ``usefulness'' of the review can be judged as either a sign of LLM involvement or to the contrary. %

These emergent and ongoing contradictions around how LLMs are, or ought to be, used in reviews and how people do incorporate them into peer review practices show that current experiences are varied, not least precisely because the practices and experiences of LLM-supported peer review are in the midst of transformation and new conventions are not yet set.

\subsection{LLM Use Is Reshaping the Knowledge Politics of Peer Review Processes}

What emerges from our results is that LLM use is reshaping the peer review process at different scales. Here we summarise the findings regarding our RQs and extrapolate to broader trends in peer review, also going beyond our ICLR 2026 case study. 

The use of LLMs in peer review is widespread, with about 56.5\% of reviews being either LLM-edited or even fully LLM-generated at ICLR 2026. Practices are not yet settled, which is best illustrated by the many contradictions we observed across and especially within interviews, see Section~\ref{sec:discussion_contradictions}. This suggests that a collective process to discuss best practices of using LLMs in peer review is needed: something that is already happening at machine learning conferences~\cite{%
baumannStopAutomatingPeer2026,singhPositionAIShould2026}, but might also be decided behind closed doors by more traditional academic publishers. While there is no clear agreement about how much reliance on LLMs is adequate or responsible, it is clear that there is both an increasing pressure to use LLMs, as well as opportunism around using them, and real concern as to what it does, see Section~\ref{sec:results_practices}. This also invites us to reflect here on the proposal for a ``critical technical practice'' by \citet{agreCriticalTechnicalPractice1997}, to argue that AI as a field continues to need self-reflection and self-awareness of its academic processes, including peer review, and the way specific political and epistemic constructions are embodied and amplified. We also observe changes in the notion of expertise and therefore the very idea of the review process and purpose. If, before, peer review was a matter of expert approval and commentary on a paper by peers, now, for some, the perceived requirement for expertise changes (because reviewers use LLMs to review parts that they usually wouldn’t understand). Thus, the idea of the review and the role of the peer reviewer changes, too. Is peer review perhaps becoming more like a filtering process, something that catches errors, rather than a process of mutual exchange, argument, and assistance, amongst experts in a way that enhances insight?

From our results in Section~\ref{sec:results_power}, we observe a shift of epistemic power through a widespread delegation of reviewing tasks to LLMs, both in terms of horizontal adoption and vertical intensification, which is associated with statistically significant differences in reviewer scores. The high prevalence of LLM-generated reviews, together with recent calls for an even wider adoption of LLMs in peer review, raises concerns about a monopoly of epistemic power over the field by the few companies that provide the technological infrastructure behind them. 
This could bring those companies into a position to shift the field towards specific directions by only accepting work deemed relevant for certain business interests. For some researchers, this may create incentives to embrace LLM-generated reviews, e.g., we asked \texttt{I6} whether they believe that the reviews for their paper, which they said were flagged by EditLens, were indeed LLM-generated, and they said no, arguing those reviews were the most positive ones. At ICLR 2026, we found only a single paper that was fully LLM-generated and that also exclusively received  LLM-generated reviews---it was rejected in the end, but there may well have been cases at other
venues where such a paper was accepted. Might LLM-generated papers that are reviewed only by LLMs be a norm in automated academia?

A monopoly of epistemic power can lead to a collapse of perspectives represented in the peer review process, i.e., a loss of epistemic diversity. We observe first indications of this in Section~\ref{sec:results_diversity} by studying linguistic diversity. While each LLM review has a higher linguistic diversity on average, the LLM-generated reviews taken together have lower diversity than all the human-written reviews combined, both in terms of vocabulary used and semantic similarity. These findings are consistent with the ``hivemind effect'' in LLM-generated reviews described by \citet{baumannStopAutomatingPeer2026}, who performed a similar analysis with review embeddings provided by OpenAI.\footnote{We note here that our use of the simpler TF-IDF review embeddings (see Section~\ref{sec:methods_linguistics}) was a deliberate design choice to focus on the domain-specific review language and increase interpretability.} We often heard statements like: ``I write my own review, and then I make it \textit{better} using the language model'' (\texttt{I6}, our emphasis). Even when reviewers say they use LLMs to ``improve'' the tone of their review, they might involuntarily reduce linguistic diversity: An embodied language using pronouns and signalling understanding or doubt might get replaced by a more technocratic and impersonal language. 
This is more widely experienced as the strangely boring nature of much LLM-generated text.
An interesting tension here is that the more confident language used by LLMs is at odds with the lower confidence score of LLM-generated reviews. How could the personal voice of reviewers and their embodied knowledge be maintained and valued in automated peer review?

As reviewing relies on various kinds of free labour, it is unsurprising that reviewers turn to LLMs in the hope of making reviewing more efficient: ``I think if I had enough time, it wouldn't help me understand the paper any better than I would on my own. But yeah, I think it just helps in terms of understanding things faster'' (\texttt{I5}). Despite several similar observations, our findings in Section~\ref{sec:results_work} did not support that reviewers turn to LLMs because they are running late, with LLM-generated reviews not being submitted meaningfully later or more frequently after the deadline. However, our results suggest that LLM-generated reviews demand a higher workload from authors, as they are more verbose, ask for more benchmarking, and authors tend to respond in more length to them. This also coincides with the first author's experience, who received three reviews for their paper at ICLR 2026 (see \citet{schindlerMCbiFMeasuringTopological2026}), of which the one flagged as LLM-generated asked for generic benchmarking on ``modern'' datasets and against ``state-of-the-art'' methods that were not directly applicable but required very time-consuming experiments. A risk is that this, in turn, incentivises authors to use LLMs to respond to extensive reviewer requests. 
The chilling effect of LLMs on peer review is perhaps best illustrated by the reduced engagement of reviewers who submitted LLM-generated reviews in the discussion phase of ICLR 2026. So are we witnessing humans gradually ``dropping out of the peer-review loop''?

\subsection{Towards Fully Automated Peer Review}

What emerges might appear as a rather bleak vision into machinic peer review processes that filter large amounts of knowledge through the gates of journals and conferences without requiring much human involvement at all. However, the figure of the ``human dropping out of the loop'' of automated peer review rests on humanist notions of the ``human'' that are challenged in the field of critical posthumanism~\cite{amooreCloudEthicsAlgorithms2020, braidottiPosthuman2013}: 1) it assumes that the human can be separated from the machine in the first place, although writing, including peer review, always involves mediation by various forms of technology; 2) it obscures that some loops were never constructed to include all humans but only certain ``experts''; and 3) it ignores that epistemological processes that centre multiplicities strive against being reduced to closed loops. Here it is also important to remember that ``traditional'' peer review was not perfect prior to LLMs, as distinctly emphasised by one of our interviewees: ``if someone's committed to being a low-effort reviewer, then, with or without AI, it's gonna manifest somehow''~(\texttt{I2}). While shifting the human reviewer's role troubles the notion of the ``expert'', it might help us understand what work is now required in peer review and what situated and embodied experiences were and still are missing in the process.

A comparison can be made to an earlier abrupt change in work. The Luddites were a movement of artisans responding to the mechanisation of previously skilled labour, in the early phases of the industrial revolution~\cite{binfieldWritingsLuddites2015}. Workers who were to be replaced by the introduction of machines selectively wrecked them. This movement is often seen as the paradigmatic response to a new technology of labour. What distinguishes the present case from the era of Luddism is that the cloth workers involved were not assembling the machines necessary for establishing their own demise. A separate class of engineers did so. The recognition that the workers in AI are automating themselves out of employment brings an air of \textit{schadenfreude} to the case of ICLR 2026. But the response should not stop there: a serious reckoning is required with the way AI is being used to intensify the rate of work, even in this context, without any necessary advantage being gained.

It could be very different. Discussing automation more generally, \citet{bastaniFullyAutomatedLuxury2019} emphasises that a different future, where the benefits of automation are collectivised, is possible. What could such a future for a ``Fully Automated Peer Review'' look like and could it be luxurious?  This is especially pertinent when the ``frontier models'' are built in part out of large-scale piracy and incorporation of hundreds of years of work~\cite{BartzAnthropicPBC2025}.  Given the right ownership and governance structures, interfaces, and forms of enquiry, this treasure trove could form an exemplary communist object~\cite{thoburnCommunistObjectsValues2010}. Indeed, AI can be seen as a partial systematisation of what Marx called the \textit{General Intellect}, the sum of all knowledge and techniques held in common between humans and machines~\cite{marxGrundrisse2005}. Capitalism, indeed, may be an impediment at this point to the most beneficial developments in AI, with only large-scale collectivisation of such resources able to handle the investment bubble and its negative ecological and epistemic effects well.  One can readily see OpenReview itself as a step in this direction as a consequence of the necessity of the collective generation and validation of knowledge in contemporary science.  Such an approach, however, is not disobliged from taking into account questions of the politics of knowledge, raised by feminist and anticolonial writers and practices, nor the questions of epistemic conformity which we have found in this research. The aporias and contradictions given in answers to our questions also register the tensions between collective standards, scientific mutual aid, the iterative or collective nature of research, and the way that the contemporary political economic structure of LLMs both disavows these whilst its technology might, with modification, potentially enhance them.

More broadly, changes to peer review brought about by LLMs raise once again the question of the composition of knowledge and power, and in a particularly acute way. What we find is that this question cannot be fully answered by even the best chosen prompt, but only by processes of recomposition, and even conflict, that reshape the capacity to ask questions, and to carry out research and reviewing.

\section{Limitations and Future Work}

We close by listing some limitations of our paper together with directions for future research.  Our interview study was constrained to a small sample size that limited representativeness. In future work, we would like to expand the scope of the interview study and also ask participants to share their reviewer IDs on OpenReview so that we can link qualitative and quantitative results more directly. The higher risks associated with deanonymisation would require stringent ethical assessment. Our interview study was inspired by workers' inquiries, but several rounds and a more extensive questionnaire would be required for a full workers' inquiry. Our quantitative results relied on AI-detection metrics~\cite{thaiEditLensQuantifyingExtent2026}, which have high accuracy, but do not constitute ground truth. And while our analysis identifies statistical associations, it cannot establish full causality. Furthermore, our theory contextualised peer review as part of more general research practices but our empirical work focused on the impact of LLMs on peer review only. It would be interesting to study automated peer review also in relation to the automation of  research and paper-writing~\cite{luEndtoendAutomationAI2026}. Finally, our work focused on a moving target, the impact of LLMs on peer review, and with the rapid increase of LLM capabilities it would be relevant to study the transformation over a longer time frame, e.g., by replicating our analysis for future conferences.

\section*{Data and Code Availability}
Python code to reproduce all our quantitative results is publicly available at: \url{https://github.com/juni-schindler/fully-automated-peer-review}. Data for the peer review process of ICLR 2026 is publicly available on OpenReview: \url{https://openreview.net/group?id=ICLR.cc/2026/Conference}. EditLens AI-detection metrics were provided by Pangram Labs (\url{https://www.pangram.com/}) and can only be shared with consent from Pangram Labs. For privacy reasons, the transcripts of the interviews cannot be shared beyond the excerpts cited in our paper. 

\section*{Acknowledgments}
Thanks to Pangram Labs for providing access to ICLR 2026 AI-detection metrics. We thank Phio Errerd and Mauricio Barahona for important conversations during the ICLR 2026 peer review process that motivated this project. We also thank Yasaman Asgari for useful discussions about ethical aspects of this study. We thank our 12 interviewees for their participation and Jens Behmenburg for help with the transcription of the interviews. We acknowledge useful discussions at the Weizenbaum Conference 2026 where preliminary results of this study were presented by the first author.

\section*{Author Contributions}
JS developed the project idea, conducted the interviews, performed the quantitative analysis of the OpenReview data, and wrote the initial paper draft. JS, GK and MF developed the theoretical foundations of this work and performed the qualitative analysis of the interview data. JS, GK and AB planned the interview questions. AB supervised the research. All authors interpreted the results, worked on the paper text, reviewed the final manuscript and approved submission.

\section*{AI Use Statement}
We used Claude Opus 5.5 for help with code implementations for the quantitative analysis. All suggested code snippets were reviewed carefully by the first and last authors. We emphasise that no AI tools were used for the qualitative analysis of the interviews.

\section*{Ethics Statement}
Our interview study followed best practices for preserving the privacy of participants and posed minimal risks or disadvantages for participants. Personal data, specifically name and surname, was only required for signing informed consent forms, and is not linked to interview data. Hence, the ethics self-assessment tool of the University of Zurich indicated that our study was exempt from full ethical review.

\begin{appendices}

\section{Details on Dictionary Expansion}\label{appx:linguistic_features}

Using our expert domain knowledge, we assemble seed keywords for each of the three concepts we intend to measure: (i) 13 seed keywords for `LLM technologies', (ii) 10 for `benchmarking' and (iii) 13 for `understanding', see Table~\ref{tab:concept_dictionaries}. To expand our seed dictionary by other relevant keywords, we apply the LGDE method~\cite{schindlerLGDELocalGraphbased2025} for dictionary expansion based on TF-IDF word vectors. We set the LGDE hyperparameters $k=5$ and $t=4$ to obtain a set of high precision candidate words and additionally filter the candidates manually. This leads to 5 discovered words for (i), 12 for (ii) and 4 for (iii), see Table~\ref{tab:concept_dictionaries}.

\begin{table}[h!]
\centering
\small
\caption{Dictionaries of three concepts measured by whole-keyword matching. %
}
\label{tab:concept_dictionaries}
\begin{tabularx}{\linewidth}{>{\raggedright\arraybackslash}p{0.2\linewidth}>{\raggedright\arraybackslash}X>{\raggedright\arraybackslash}X}
\toprule
Concept & Seed keywords & LGDE discovered keywords \\
\midrule
(i)~LLM technologies & transformer, llm, large language model, gpt, chatgpt, bert, llama, gemini, claude, qwen, deepseek, mistral, gemma & attention, heads, opus, roberta, sonnet \\
\addlinespace
(ii)~Benchmarking & benchmark, benchmarking, state-of-the-art, sota, leaderboard, baseline, outperform, outperformed, outperforming, metric & annotated, annotation, annotations, annotator, annotators, cohen, evaluate, evaluating, evaluation, iaa, kappa, krippendorff \\
\addlinespace
(iii)~Understanding & insight, insightful, intuition, why, explain, explained, explaining, explanation, rationale, interpret, interpretation, understand, understanding & believes, puzzle, puzzles, thinks \\
\bottomrule
\end{tabularx}
\end{table}

\section{Details on Qualitative Analysis}

\subsection{Questions for Semi-Structured Interviews}\label{appx:interview_questions}

The interviews were conducted by the first author. Each interview started with three short survey questions:

\begin{itemize}
  \item Are you an attendee or presenter at ICLR?
  \item How many years have you been working in machine learning (ML, understood as a broad area)?
  \item Do you work in industry, academia, or somewhere else?
\end{itemize}

The survey was followed by a roughly 15 minute semi-structured interview consisting of three lead questions and some follow up questions.
\begin{itemize}
  \item As an author: Have you received reviews to your paper that you think were LLM-generated? What made you think that the reviews you received were LLM-generated? Is there anything about the content that made you think that? How valuable was the feedback compared to human-written reviews?
  \item As a reviewer: What are the risks and benefits of using LLMs for peer review in your experience as a reviewer? How do you use LLMs in writing your reviews? What did you notice when using LLMs in writing your reviews?
  \item As a researcher: How does the use of LLMs in peer review impact your academic practice? Does it impact your motivation or sense of academic integrity? Have you noticed any implications of LLM use in peer review on ML research? Could you give an example?
\end{itemize}

\subsection{Reflexive Thematic Analysis}\label{appx:interview_coding}

\begin{figure}[thb!]
  \centering
  \includegraphics[width=1\linewidth]{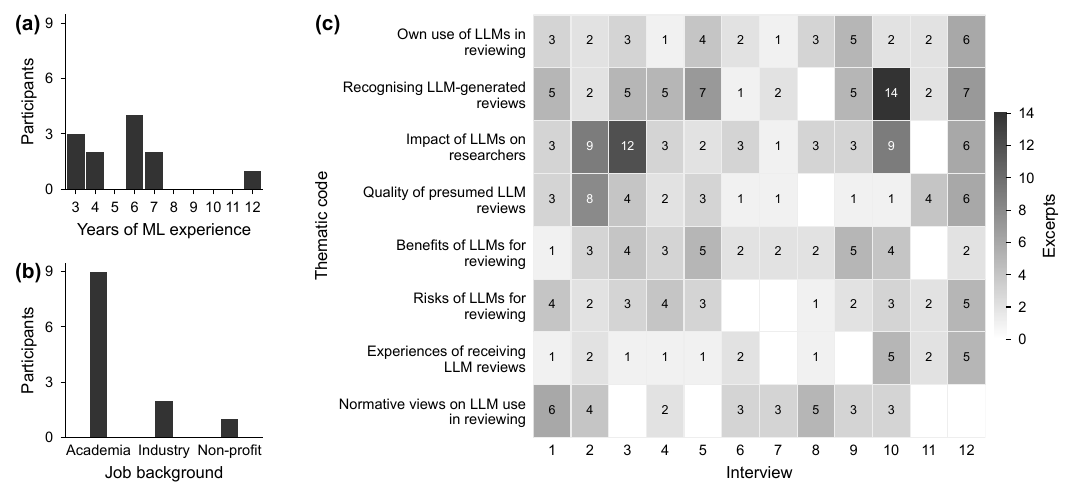}
  \caption{Qualitative interviews during ICLR 2026 conference. \textbf{(a)} Years of ML experience and \textbf{(b)} job background of interviewees. \textbf{(c)} Thematic coding of interviews.}
  \label{fig:interview_coding}
\end{figure}

We report in Figure~\ref{fig:interview_coding}~(a) and (b) the minimal demographic information collected in our survey and in (c) a summary of the thematic coding described in Section~\ref{sec:methods_interview_analysis}.

\end{appendices}

\bibliographystyle{compling}
\bibliography{references}

\end{document}